# Volume relaxation through non-affine modifier reorganization in sodium silicate glasses

Masahiro Shimizu[a,*], Yuya Hamada[b], Kazutaka Hayashi[b], Satoshi Yoshida[b], Shingo Urata[b]

[a] National Institute of Advanced Industrial Science and Technology, Ikeda, Osaka 563-8577, Japan
[b] AGC, Inc., Yokohama, Kanagawa 230-0045, Japan

*E-mail: masahiro.shimizu@aist.go.jp

## Abstract

We investigated cooling-rate-dependent volume relaxation in NS2 ($Na_2O·2SiO_2$) and NS3 ($Na_2O·3SiO_2$) sodium silicate glasses using molecular dynamics simulations. Glass volume decreased as the cooling rate was reduced from 10 to 0.02 K $ps^{-1}$. Na- and non-bridging-oxygen (NBO)-centered Voronoi regions accounted for 98.2% of the total contraction in NS2 and 85.0% in NS3. Here, CN(A–B) denotes the average number of B atoms coordinated to an A atom. CN(NBO–Na) was associated with the combined Na- and NBO-centered volume ($R^2$ = 0.738 for NS2 and 0.838 for NS3). Including CN(BO–Na) increased $R^2$ to 0.820 and 0.904, respectively. After isotropic scaling to a common reference volume, Na–Na and NBO–NBO correlations showed cooling-rate-dependent changes. In NS3, the affine-referenced cumulative Na–Na neighbor count at 8 Å was 1.51% higher at 0.02 than at 10 K $ps^{-1}$, with a 95% bootstrap confidence interval excluding zero. These results indicate modifier reorganization beyond uniform contraction.

Thermal history affects the density and dimensional stability of oxide glasses through structural relaxation. Understanding this relaxation requires identifying how the atomic network and modifier environments respond to thermal history. The modified random network (MRN) model describes alkali silicate glasses as interconnected Si–O networks containing heterogeneous modifier-rich regions [1–3]. Bridging oxygen (BO) and non-bridging oxygen (NBO) are generally defined as oxygen atoms bonded to two and one four-coordinated Si atoms, respectively. In sodium silicate glasses, Na acts as a network modifier, generating NBOs and altering network connectivity. Molecular-dynamics simulations have shown that cooling rate affects glass density and structure beyond the nearest-neighbor Si–O environment [4,5].

Diffraction, simulation, and spectroscopic studies have revealed medium-range order and composition-dependent Na environments in alkali silicate glasses [4–10]. Cooling-rate-dependent changes in silicate-ring topology have also been reported [5]. In our previous study of soda–lime silicate glass, thermal shrinkage below the glass transition temperature was associated with Na redistribution toward ring centers and changes in Na coordination [11]. However, which atomic regions contribute to cooling-induced contraction and how their local coordination relates to volume relaxation remain unclear.

NMR measurements have revealed both BO and NBO in Na coordination environments, suggesting a more homogeneous Na distribution than that envisaged by the conventional MRN model [12]. Atomistic simulations have also linked Na dynamics to NBO-rich environments and local packing [13]. More recent studies have examined Na-rich organization and network structure [14], while Na–O electrostriction has been proposed as a possible origin of local oxygen rearrangement [15]. Nevertheless, the quantitative relationship between modifier coordination and cooling-induced volume contraction remains poorly understood.

Here, we combine species-resolved Voronoi analysis, Na coordination statistics, and affine-referenced spatial correlations to investigate volume relaxation in NS2 and NS3 glasses. CN(A–B) denotes the coordination number of species B around species A. We quantify species contributions to contraction and examine how CN(NBO–Na) and CN(BO–Na) relate to the combined Na- and NBO-centered volume. We then compare Na–Na and NBO–NBO correlations after scaling atomic coordinates and simulation cells to a common reference volume to distinguish structural reorganization from uniform contraction.

We simulated NS2 ($Na_2O \cdot 2SiO_2$; 4050 atoms) and NS3 ($Na_2O \cdot 3SiO_2$; 4020 atoms) using LAMMPS with the Du–Teter potential and periodic boundary conditions [16,17]. Four cooling rates (0.02, 0.1, 1, and 10 K $ps^{-1}$) were examined, with 18 defect-free configurations selected per composition and cooling rate (144 in total) using a 2.00 Å Si–O cutoff (Figure S1). Each configuration was stabilized for 10 ps at 2500 K under NVE with temperature rescaling, equilibrated for 100 ps under NPT at 1 bar, cooled to 300 K under NPT, and held for 1 ns at 300 K. The timestep was 1 fs, thermostat and barostat damping times were 0.1 and 1.0 ps, respectively, and a 10 Å Buckingham cutoff and Ewald electrostatics were used.

CN(NBO–Na) and CN(BO–Na) were calculated using a 3.0 Å Na–O cutoff. Atomic volumes were obtained by periodic Voronoi tessellation. The Na–Na cutoffs were 4.17 Å (NS2) and 4.25 Å (NS3), based on the first RDF minimum, while the NBO–NBO cutoffs were 4.49 and 4.51 Å, respectively, based on the minimum following the second peak (Figure S1). All NBO–NBO pairs within these cutoffs were included, including intra-tetrahedral pairs.

Each configuration was treated as an independent statistical unit, with group means and SEM calculated from configuration-level averages. Ordinary least-squares models were fitted separately to 72 configurations per composition. To distinguish structural changes from uniform contraction, atomic coordinates and simulation cells were isotropically scaled to the composition-specific mean cell volume at 10 K $ps^{-1}$. The scaling factor was defined as follows:

$$\lambda_{\mathrm{i}} = \left( \frac{\langle V_{\mathrm{cell}} \rangle_{10}}{V_{\mathrm{cell,i}}} \right)^{\frac{1}{3}} \tag{1}$$

Here, $V_{\mathrm{cell}}$ is the cell volume of configuration i, and $\langle V_{\mathrm{cell}} \rangle_{10}$ denotes the composition-specific mean cell volume at 10 K $ps^{-1}$. The Cartesian atomic coordinates and simulation cell matrix were both scaled by $\lambda_{\mathrm{i}}$, as defined in Eq. (2).

$$\mathbf{r}_{\mathrm{i,aff}} = \lambda_{\mathrm{i}} \, \mathbf{r}_{\mathrm{i}}, \quad \mathbf{H}_{\mathrm{i,aff}} = \lambda_{\mathrm{i}} \, \mathbf{H}_{\mathrm{i}} \tag{2}$$

Here, $\mathbf{r}_{\mathrm{i}}$ and $\mathbf{H}_{\mathrm{i}}$ denote the Cartesian atomic coordinates and simulation cell matrix of configuration (i), respectively. The cumulative same-species neighbor count, $M_{\mathrm{aff}}(r)$, was recalculated for each scaled configuration under periodic boundary conditions. The affine-referenced response between the slowest and fastest cooling rates was then defined as follows:

$$\Delta M_{\mathrm{aff}}(r) = 100 \left[ \frac{\langle M_{\mathrm{aff}}(r) \rangle_{0.02}}{\langle M_{\mathrm{aff}}(r) \rangle_{10}} - 1 \right] (\%) \tag{3}$$

Equation (3) uses the ratio of ensemble means rather than the mean of configuration-wise ratios. The affine-referenced response describes changes in spatial correlations beyond isotropic scaling, not atom-resolved non-affine displacements. Statistical uncertainty was evaluated using 5,000 configuration-level bootstrap replicates. For the $R^2$ comparison, configurations were resampled within each composition and cooling-rate group, and the models were refitted. For Figure 4, configurations were independently resampled within the 0.02 and 10 K $ps^{-1}$ groups. Pointwise 95% confidence intervals were calculated at 4–10 Å in 1 Å steps without multiple-comparison adjustment.

Additionally, the $Q^n$ distribution was evaluated to characterize the connectivity of the silicate network. Here, $Q^n$ denotes a $SiO_4$ tetrahedral unit containing n BOs, where n ranges from 0 to 4. The remaining $(4 - n)$ oxygen atoms are NBOs. Thus, $Q^0$ represents an isolated $SiO_4$ tetrahedron, whereas $Q^4$ represents a fully polymerized tetrahedral unit connected to four neighboring tetrahedra through BOs. The fraction of each $Q^n$ species was calculated as the number of Si atoms belonging to that species divided by the total number of Si atoms.

Figure 1 shows that Na- and NBO-centered regions account for 98.2% of the total volume contraction in NS2 and 85.0% in NS3 between 10 and 0.02 K $ps^{-1}$. Species contributions were calculated from changes in species-summed Voronoi volumes normalized by the total cell-volume change. Molar volumes decreased from 75.01 to 74.11 $cm^3$ $mol^{-1}$ in NS2 and from 102.34 to 100.46 $cm^3$ $mol^{-1}$ in NS3. The combined Na- and NBO-centered volume is defined in Eq. (4):

$$V_{\mathrm{Na+NBO}}^{tot} = N_{Na} \overline{V_{Na}} + N_{NBO} \overline{V_{NBO}} \tag{4}$$

Here, $N_{\mathrm{Na}}$ and $N_{\mathrm{NBO}}$ denote the numbers of Na and NBO atoms, respectively, while $\overline{V_{Na}}$ and $\overline{V_{NBO}}$ represent their respective mean atomic Voronoi volumes within each configuration.

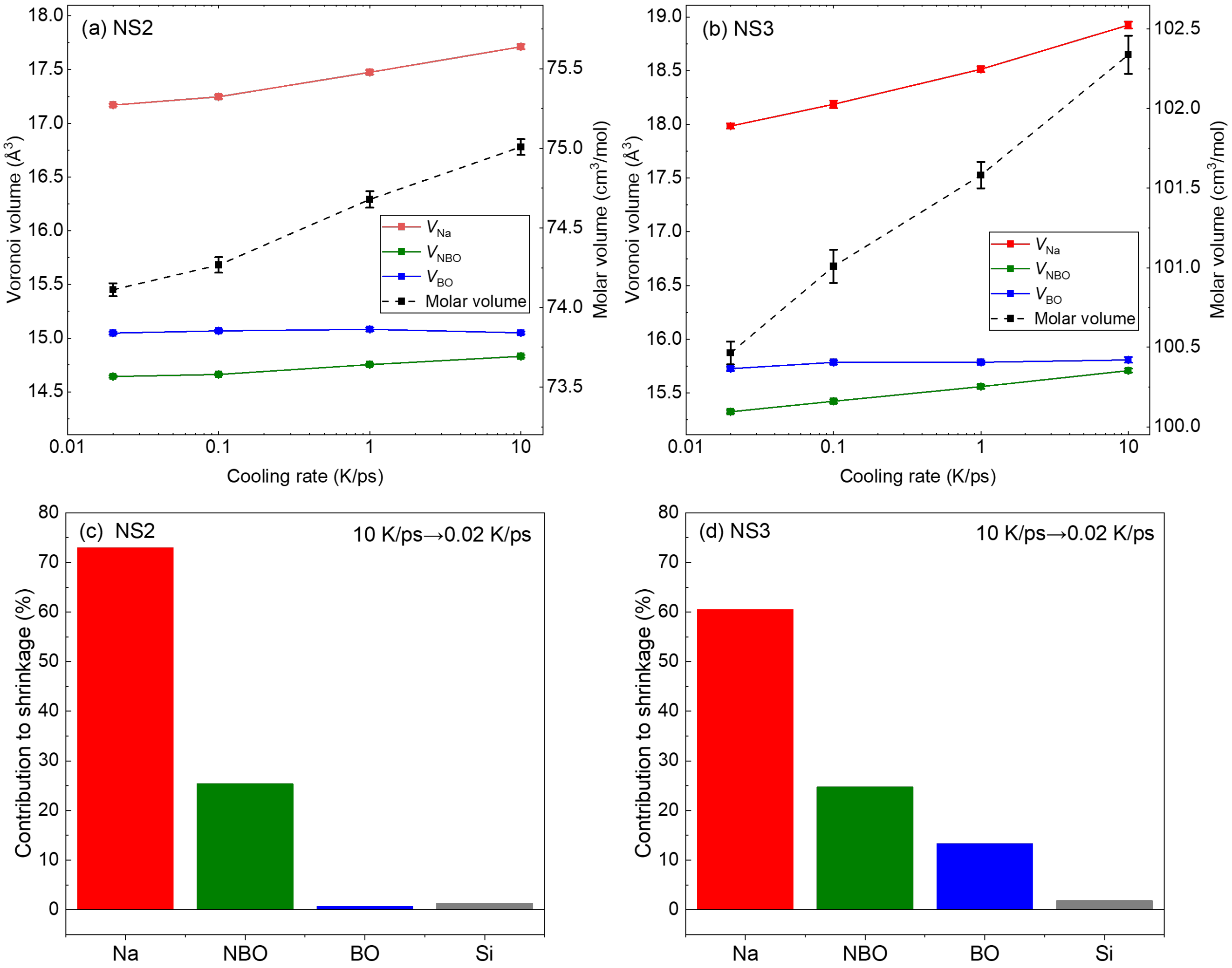

**Figure 1. Species-resolved contributions to cooling-induced volume relaxation. (a,b) Mean atomic Voronoi volumes of Na, NBO, and BO (left-hand vertical axes) and molar volume (right-hand vertical axes) for NS2 and NS3. Error bars indicate SEM across 18 independent configurations per group. (c,d) Species contributions to volume contraction between 10 and 0.02 K ps$^{-1}$, normalized by the total cell-volume change. Positive and negative values indicate contraction and expansion, respectively.**

CN(NBO–Na) was associated with the combined Na- and NBO-centered volume, with $R^2$ values of 0.738 for NS2 and 0.838 for NS3. Including CN(BO–Na) increased $R^2$ to 0.820 and 0.904, respectively (Figure 2 and Table 1). The fitted models are given by Eqs. (5) and (6). Bootstrap analysis showed that the NS3–NS2 differences in $R^2$ were 0.099 (95% CI: 0.003 to 0.209) for Model-1 and 0.083 (95% CI: 0.025 to 0.144) for Model-2. Both confidence intervals excluded zero, indicating significantly higher $R^2$ values for NS3 than for NS2. These pooled-rate associations may reflect both within-rate and between-rate variation.

**Table 1. Ordinary least-squares regression coefficients and coefficients of determination for the combined Na- and NBO-centered Voronoi volume. Model-1 includes CN(NBO–Na) as the explanatory variable, whereas Model-2 additionally includes CN(BO–Na). The coefficients a, b, and c represent the intercept and the regression coefficients for CN(NBO–Na) and CN(BO–Na), respectively. All coefficients are expressed in Å$^3$.**

| Composition | Model | $a$ (Å$^3$) | $b$ (Å$^3$) | $c$ (Å$^3$) | $R^2$ |
| --- | --- | --- | --- | --- | --- |
| NS2 | Model-1 | 48879.9 | −5549.0 | — | 0.738 |
| NS2 | Model-2 | 52079.5 | −5547.8 | −3636.3 | 0.820 |
| NS3 | Model-1 | 39564.1 | −5248.1 | — | 0.838 |
| NS3 | Model-2 | 42612.4 | −5295.8 | −4609.7 | 0.904 |

$$\mathrm{Model-1:}\ V_{\mathrm{Na+NBO}}^{tot} = a + b\,\mathrm{CN(NBO-Na)} \tag{5}$$

$$\mathrm{Model-2:}\ \mathrm{V}_{\mathrm{Na+NBO}}^{\mathrm{tot}} = a + b\,\mathrm{CN(NBO-Na)} + c\,\mathrm{CN(BO-Na)} \tag{6}$$

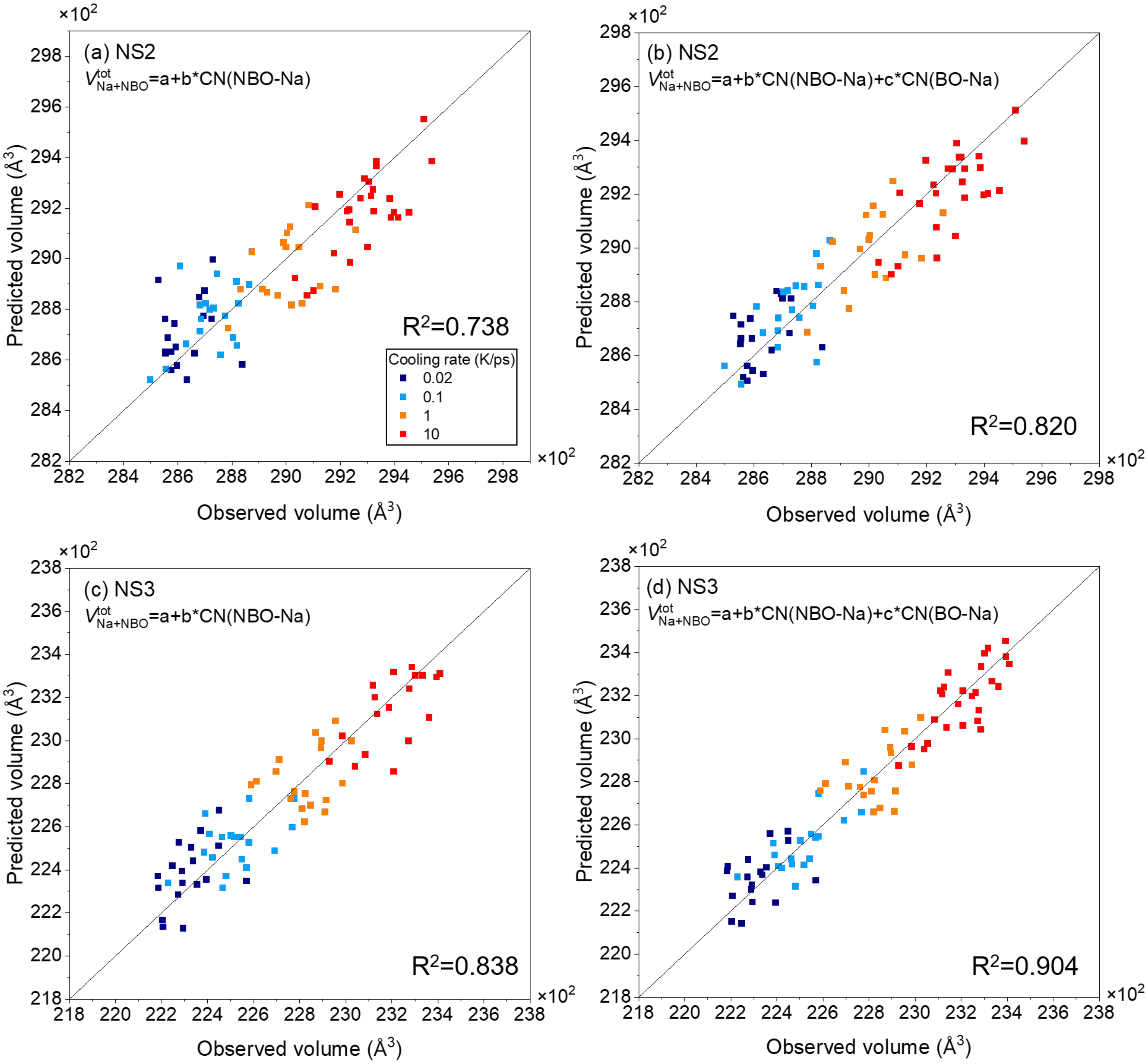

**Figure 2. Observed versus fitted Na- and NBO-centered Voronoi volumes. (a,b) NS2 and (c,d) NS3. Panels (a,c) show Model-1 using CN(NBO–Na), while (b,d) show Model-2 additionally including CN(BO–Na). The response variable is the combined Na- and NBO-centered Voronoi volume defined in Eq. (4). Each point represents an independent configuration, colored by cooling rate. Dashed lines indicate identity.**

Figure 1 and the regression models provide complementary information on volume relaxation. The Voronoi analysis identifies the species contributing to net contraction, whereas the regression relates Na coordination to variations in the combined Na- and NBO-centered volume among configurations. The relatively small contribution of BO-centered regions to the total volume contraction does not contradict the improved fit obtained by including CN(BO–Na). This improvement suggests that BO-centered Na coordination provides additional structural information associated with the Na/NBO volume, without establishing a causal relationship.

As shown in Figure 3, slower cooling is accompanied by an increased fraction of NBOs with high Na coordination. The fraction with CN(NBO–Na) $\geq 4$ increases from 52.6% to 56.3% in NS2 and from 32.7% to 40.0% in NS3. These changes accompany contraction of the Na- and NBO-centered regions.

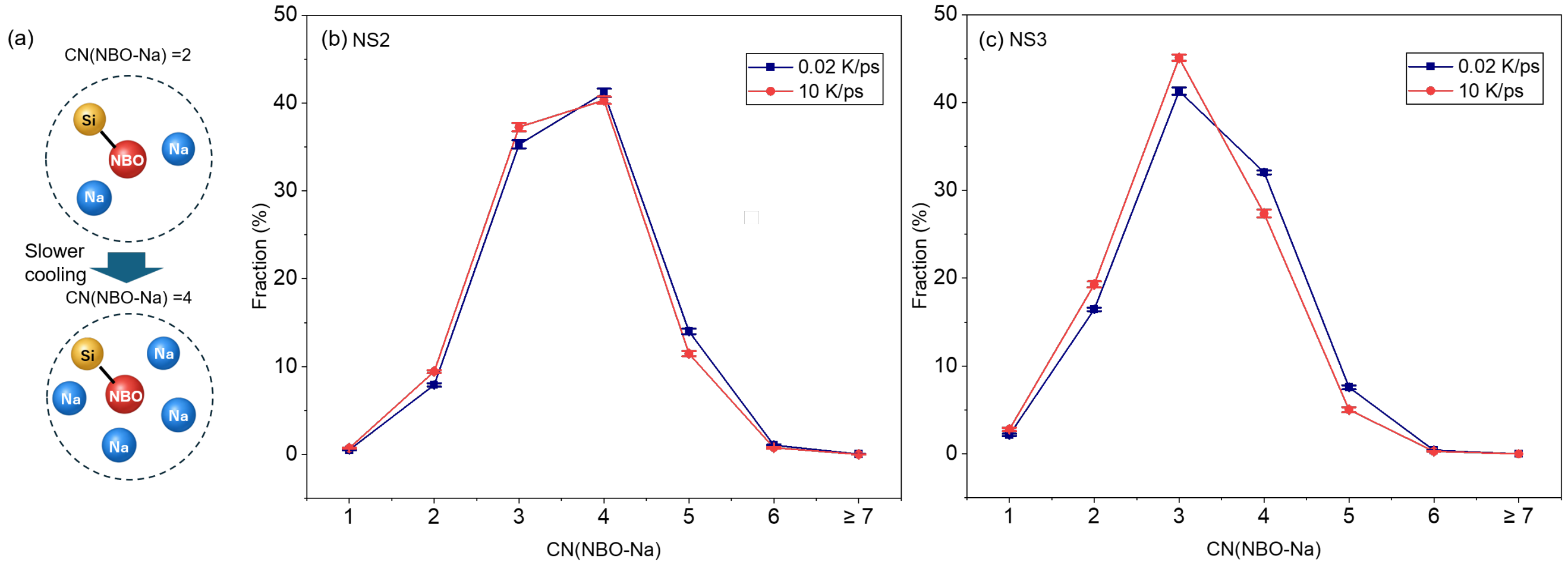

**Figure 3. Cooling-rate dependence of NBO-centered Na sharing. (a) Definition and schematic illustration of CN(NBO–Na) using a 3.0 Å cutoff. (b,c) Configuration-averaged fractions of NBOs in each CN category for NS2 and NS3, respectively, at 0.02 and 10 K $ps^{-1}$. Error bars indicate SEM across 18 independent configurations per group.**

In both NS2 and NS3, the mean distance from a six-membered Si-ring center to the nearest Na is greater at 0.02 than at 10 K $ps^{-1}$ (Figure S2). This contrasts with our earlier soda–lime silicate study [11]. $Ca^{2+}$ shows a stronger preference for NBO than $Na^{+}$ in simulations of soda–lime–silica liquids [18], which may help explain the different modifier environments. However, these studies do not establish that Ca causes the contrast. Na-centered BO and NBO coordination also varies with cooling rate (Figure S3).

After affine referencing, Na–Na and NBO–NBO spatial correlations differ between cooling rates (Figure 4c,d). In NS3, the Na–Na response at 8 Å is 1.51%, and its pointwise 95% bootstrap confidence interval excludes zero. Because atomic coordinates and simulation cells were scaled to a common volume, these differences cannot be explained by uniform contraction alone.

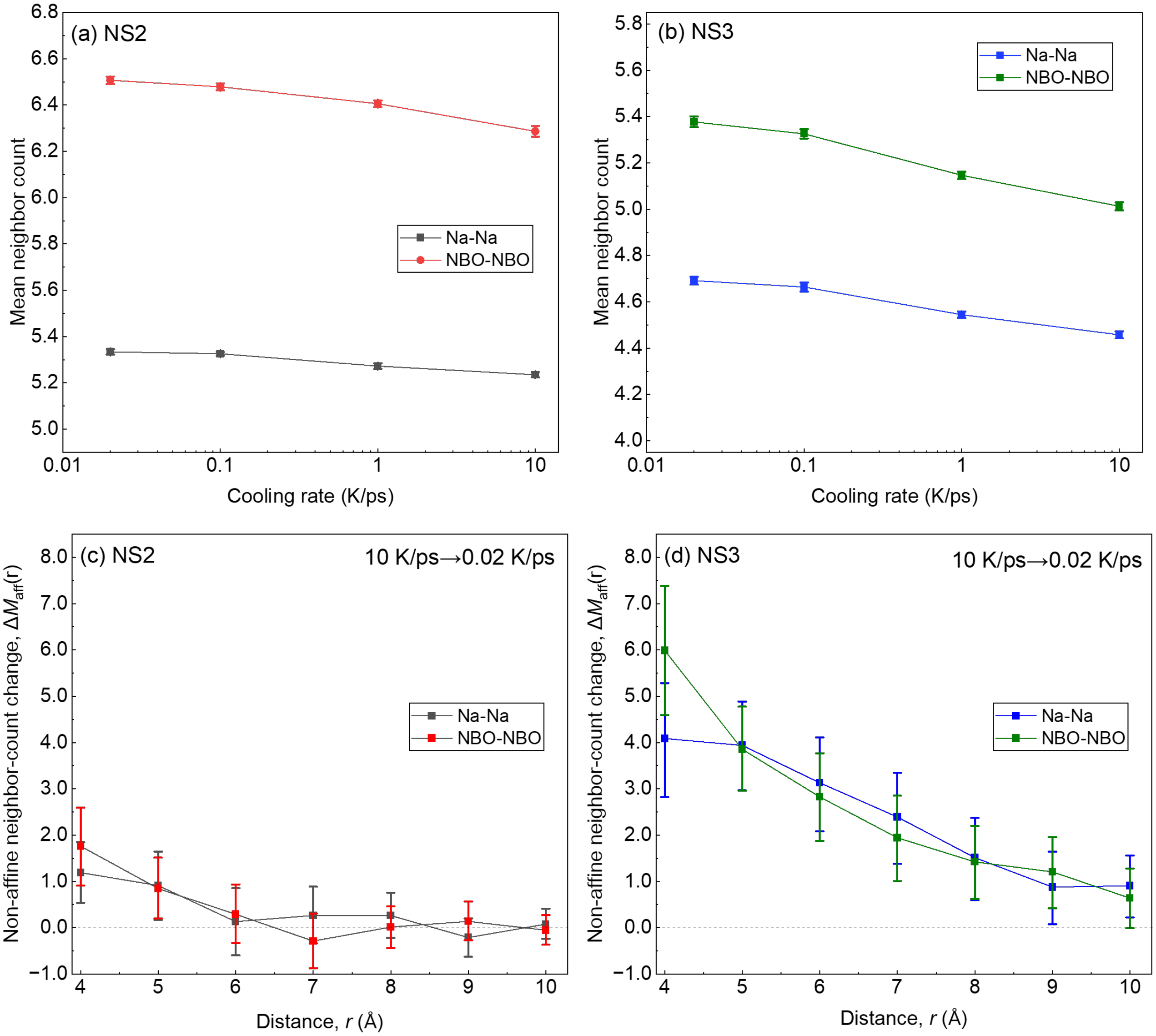

**Figure 4. Short-range modifier-network connectivity and affine-referenced spatial correlations. (a,b) Na–Na and NBO–NBO neighbor counts for NS2 and NS3, respectively, using composition-specific RDF-derived cutoffs. Error bars indicate SEM across independent configurations. (c,d) Percentage changes in ensemble-mean cumulative neighbor counts between 0.02 and 10 K $ps^{-1}$ after isotropic scaling of atomic coordinates and simulation cells to the composition-specific mean volume at 10 K $ps^{-1}$. Error bars indicate pointwise 95% confidence intervals from 5,000 configuration-level bootstrap resamples at 4–10 Å (1 Å steps).**

The affine-referenced response differs between NS2 and NS3, with changes extending over a relatively wider distance range in NS3. This may reflect differences in NBO content and Si–O network polymerization, which affect the local environments of network modifiers. To further examine the compositional dependence of the structural response to cooling rate, the $Q^n$ distributions were analyzed (Table S4). In NS3, slower cooling resulted in a decrease in the $Q^3$ fraction and a monotonic increase in the $Q^4$ fraction, whereas NS2 exhibited a different response. The increase in $Q^4$ indicates a larger fraction of $SiO_4$ tetrahedra without NBOs. Since the total number of NBOs is constrained by the glass composition, this change implies a redistribution of NBOs among the remaining tetrahedra. These results provide additional structural evidence for the composition-dependent response to cooling rate, although the relationship between $Q^n$ redistribution and the observed changes in Na/NBO spatial correlations remains to be established.

In summary, the main findings are as follows:

1. Cooling-induced volume contraction is concentrated in Na- and NBO-centered Voronoi regions.
2. NBO-centered Na coordination is strongly associated with the combined Na- and NBO-centered volume.
3. Affine-referenced analysis reveals changes in Na–Na and NBO–NBO spatial correlations beyond uniform contraction in both NS2 and NS3.

These findings suggest that cooling-induced volume relaxation is associated with changes in the local packing and spatial organization of network modifiers, beyond uniform volumetric contraction.

# Supporting Information

# S1. Configuration screening and selection

Candidate configurations were screened using a fixed Si–O cutoff of 2.00 Å. A configuration was classified as defect-free only if the counts of three-coordinated Si, fivefold-or-higher-coordinated Si, other non-fourfold Si, free O, threefold-or-higher-coordinated O, and O excluded from BO/NBO classification were all zero. Thus, all Si atoms were four-coordinated and every O atom was classified as BO or NBO. For each composition and cooling rate, 18 defect-free configurations were selected in ascending order. The same selected configurations were used for the distance-dependent analysis of M(r) at 4–10 Å in 1 Å increments.

Of 227 candidate configurations, 157 passed the defect-free screening and 70 were excluded. Among the excluded configurations, 64 contained free O without fivefold-or-higher-coordinated Si, five contained fivefold-or-higher-coordinated Si without free O, and one contained both. Eighteen defect-free configurations were retained in each of the eight composition–cooling-rate groups (144 configurations in total; Tables S1–S2).

**Table S1. Screening outcome by composition and cooling rate.**

| Composition | Cooling rate (K $ps^{-1}$) | Candidate configurations | Defect-free configurations | Selected configurations |
| --- | --- | --- | --- | --- |
| NS2 | 0.02 | 20 | 19 | 18 |
| NS2 | 0.1 | 30 | 22 | 18 |
| NS2 | 1 | 31 | 19 | 18 |
| NS2 | 10 | 55 | 20 | 18 |
| NS3 | 0.02 | 20 | 20 | 18 |
| NS3 | 0.1 | 20 | 19 | 18 |
| NS3 | 1 | 20 | 18 | 18 |
| NS3 | 10 | 31 | 20 | 18 |
| Total | — | 227 | 157 | 144 |

**Table S2. Candidate-level screening record for all 227 configurations. Candidate numbers 1–227 identify source records.**

| Candidate No. | Composition | Cooling rate (K $ps^{-1}$) | 5+ Si count | FO count | 3-coordinate O count | Rejected |
| --- | --- | --- | --- | --- | --- | --- |
| 1 | NS2 | 0.02 | 0 | 0 | 0 | No |
| 2 | NS2 | 0.02 | 0 | 0 | 0 | No |
| 3 | NS2 | 0.02 | 0 | 0 | 0 | No |
| 4 | NS2 | 0.02 | 0 | 0 | 0 | No |
| 5 | NS2 | 0.02 | 0 | 0 | 0 | No |
| 6 | NS2 | 0.02 | 0 | 0 | 0 | No |
| 7 | NS2 | 0.02 | 0 | 0 | 0 | No |
| 8 | NS2 | 0.02 | 0 | 0 | 0 | No |
| 9 | NS2 | 0.02 | 0 | 0 | 0 | No |

| Candidate No. | Composition | Cooling rate (K $ps^{-1}$) | 5+ Si count | FO count | 3-coordinate O count | Rejected |
|---|---|---|---|---|---|---|
| 10 | NS2 | 0.02 | 0 | 0 | 0 | No |
| 11 | NS2 | 0.02 | 0 | 0 | 0 | No |
| 12 | NS2 | 0.02 | 0 | 0 | 0 | No |
| 13 | NS2 | 0.02 | 0 | 0 | 0 | No |
| 14 | NS2 | 0.02 | 0 | 1 | 0 | Yes |
| 15 | NS2 | 0.02 | 0 | 0 | 0 | No |
| 16 | NS2 | 0.02 | 0 | 0 | 0 | No |
| 17 | NS2 | 0.02 | 0 | 0 | 0 | No |
| 18 | NS2 | 0.02 | 0 | 0 | 0 | No |
| 19 | NS2 | 0.02 | 0 | 0 | 0 | No |
| 20 | NS2 | 0.02 | 0 | 0 | 0 | No |
| 21 | NS2 | 0.1 | 0 | 0 | 0 | No |
| 22 | NS2 | 0.1 | 0 | 0 | 0 | No |
| 23 | NS2 | 0.1 | 0 | 0 | 0 | No |
| 24 | NS2 | 0.1 | 0 | 0 | 0 | No |
| 25 | NS2 | 0.1 | 0 | 2 | 0 | Yes |
| 26 | NS2 | 0.1 | 0 | 1 | 0 | Yes |
| 27 | NS2 | 0.1 | 0 | 1 | 0 | Yes |
| 28 | NS2 | 0.1 | 0 | 0 | 0 | No |
| 29 | NS2 | 0.1 | 0 | 0 | 0 | No |
| 30 | NS2 | 0.1 | 0 | 0 | 0 | No |
| 31 | NS2 | 0.1 | 0 | 0 | 0 | No |
| 32 | NS2 | 0.1 | 0 | 0 | 0 | No |
| 33 | NS2 | 0.1 | 0 | 0 | 0 | No |
| 34 | NS2 | 0.1 | 0 | 1 | 0 | Yes |
| 35 | NS2 | 0.1 | 0 | 0 | 0 | No |
| 36 | NS2 | 0.1 | 0 | 0 | 0 | No |
| 37 | NS2 | 0.1 | 0 | 0 | 0 | No |
| 38 | NS2 | 0.1 | 0 | 0 | 0 | No |
| 39 | NS2 | 0.1 | 0 | 0 | 0 | No |
| 40 | NS2 | 0.1 | 0 | 1 | 0 | Yes |
| 41 | NS2 | 0.1 | 0 | 1 | 0 | Yes |
| 42 | NS2 | 0.1 | 0 | 0 | 0 | No |

| **Candidate No.** | **Composition** | **Cooling rate (K $ps^{-1}$)** | **5+ Si count** | **FO count** | **3-coordinate O count** | **Rejected** |
|---|---|---|---|---|---|---|
| 43 | NS2 | 0.1 | 0 | 1 | 0 | Yes |
| 44 | NS2 | 0.1 | 0 | 0 | 0 | No |
| 45 | NS2 | 0.1 | 0 | 0 | 0 | No |
| 46 | NS2 | 0.1 | 0 | 0 | 0 | No |
| 47 | NS2 | 0.1 | 0 | 0 | 0 | No |
| 48 | NS2 | 0.1 | 0 | 0 | 0 | No |
| 49 | NS2 | 0.1 | 0 | 0 | 0 | No |
| 50 | NS2 | 0.1 | 0 | 1 | 0 | Yes |
| 51 | NS2 | 1.0 | 0 | 1 | 0 | Yes |
| 52 | NS2 | 1.0 | 0 | 0 | 0 | No |
| 53 | NS2 | 1.0 | 0 | 1 | 0 | Yes |
| 54 | NS2 | 1.0 | 0 | 0 | 0 | No |
| 55 | NS2 | 1.0 | 0 | 0 | 0 | No |
| 56 | NS2 | 1.0 | 0 | 1 | 0 | Yes |
| 57 | NS2 | 1.0 | 0 | 0 | 0 | No |
| 58 | NS2 | 1.0 | 0 | 0 | 0 | No |
| 59 | NS2 | 1.0 | 0 | 0 | 0 | No |
| 60 | NS2 | 1.0 | 0 | 2 | 0 | Yes |
| 61 | NS2 | 1.0 | 0 | 0 | 0 | No |
| 62 | NS2 | 1.0 | 0 | 1 | 0 | Yes |
| 63 | NS2 | 1.0 | 0 | 1 | 0 | Yes |
| 64 | NS2 | 1.0 | 0 | 1 | 0 | Yes |
| 65 | NS2 | 1.0 | 0 | 0 | 0 | No |
| 66 | NS2 | 1.0 | 0 | 0 | 0 | No |
| 67 | NS2 | 1.0 | 0 | 1 | 0 | Yes |
| 68 | NS2 | 1.0 | 0 | 2 | 0 | Yes |
| 69 | NS2 | 1.0 | 0 | 1 | 0 | Yes |
| 70 | NS2 | 1.0 | 0 | 2 | 0 | Yes |
| 71 | NS2 | 1.0 | 0 | 0 | 0 | No |
| 72 | NS2 | 1.0 | 0 | 0 | 0 | No |
| 73 | NS2 | 1.0 | 0 | 0 | 0 | No |
| 74 | NS2 | 1.0 | 0 | 0 | 0 | No |
| 75 | NS2 | 1.0 | 0 | 0 | 0 | No |

| **Candidate No.** | **Composition** | **Cooling rate (K $ps^{-1}$)** | **5+ Si count** | **FO count** | **3-coordinate O count** | **Rejected** |
|---|---|---|---|---|---|---|
| 76 | NS2 | 1.0 | 0 | 0 | 0 | No |
| 77 | NS2 | 1.0 | 0 | 1 | 0 | Yes |
| 78 | NS2 | 1.0 | 0 | 0 | 0 | No |
| 79 | NS2 | 1.0 | 0 | 0 | 0 | No |
| 80 | NS2 | 1.0 | 0 | 0 | 0 | No |
| 81 | NS2 | 1.0 | 0 | 0 | 0 | No |
| 82 | NS2 | 10.0 | 0 | 1 | 0 | Yes |
| 83 | NS2 | 10.0 | 0 | 0 | 0 | No |
| 84 | NS2 | 10.0 | 0 | 1 | 0 | Yes |
| 85 | NS2 | 10.0 | 0 | 2 | 0 | Yes |
| 86 | NS2 | 10.0 | 0 | 5 | 0 | Yes |
| 87 | NS2 | 10.0 | 0 | 1 | 0 | Yes |
| 88 | NS2 | 10.0 | 0 | 4 | 0 | Yes |
| 89 | NS2 | 10.0 | 0 | 1 | 0 | Yes |
| 90 | NS2 | 10.0 | 0 | 0 | 0 | No |
| 91 | NS2 | 10.0 | 0 | 3 | 0 | Yes |
| 92 | NS2 | 10.0 | 0 | 1 | 0 | Yes |
| 93 | NS2 | 10.0 | 0 | 1 | 0 | Yes |
| 94 | NS2 | 10.0 | 0 | 0 | 0 | No |
| 95 | NS2 | 10.0 | 0 | 1 | 0 | Yes |
| 96 | NS2 | 10.0 | 0 | 2 | 0 | Yes |
| 97 | NS2 | 10.0 | 0 | 2 | 0 | Yes |
| 98 | NS2 | 10.0 | 0 | 1 | 0 | Yes |
| 99 | NS2 | 10.0 | 0 | 1 | 0 | Yes |
| 100 | NS2 | 10.0 | 0 | 0 | 0 | No |
| 101 | NS2 | 10.0 | 0 | 2 | 0 | Yes |
| 102 | NS2 | 10.0 | 0 | 2 | 0 | Yes |
| 103 | NS2 | 10.0 | 0 | 1 | 0 | Yes |
| 104 | NS2 | 10.0 | 0 | 3 | 0 | Yes |
| 105 | NS2 | 10.0 | 0 | 0 | 0 | No |
| 106 | NS2 | 10.0 | 0 | 1 | 0 | Yes |
| 107 | NS2 | 10.0 | 0 | 1 | 0 | Yes |
| 108 | NS2 | 10.0 | 0 | 1 | 0 | Yes |

| Candidate No. | Composition | Cooling rate ($K\ ps^{-1}$) | 5+ Si count | FO count | 3-coordinate O count | Rejected |
|---|---|---|---|---|---|---|
| 109 | NS2 | 10.0 | 0 | 1 | 0 | Yes |
| 110 | NS2 | 10.0 | 0 | 0 | 0 | No |
| 111 | NS2 | 10.0 | 0 | 1 | 0 | Yes |
| 112 | NS2 | 10.0 | 0 | 0 | 0 | No |
| 113 | NS2 | 10.0 | 0 | 2 | 0 | Yes |
| 114 | NS2 | 10.0 | 0 | 0 | 0 | No |
| 115 | NS2 | 10.0 | 0 | 1 | 0 | Yes |
| 116 | NS2 | 10.0 | 0 | 0 | 0 | No |
| 117 | NS2 | 10.0 | 0 | 0 | 0 | No |
| 118 | NS2 | 10.0 | 0 | 0 | 0 | No |
| 119 | NS2 | 10.0 | 0 | 0 | 0 | No |
| 120 | NS2 | 10.0 | 0 | 1 | 0 | Yes |
| 121 | NS2 | 10.0 | 1 | 1 | 0 | Yes |
| 122 | NS2 | 10.0 | 0 | 1 | 0 | Yes |
| 123 | NS2 | 10.0 | 0 | 0 | 0 | No |
| 124 | NS2 | 10.0 | 0 | 2 | 0 | Yes |
| 125 | NS2 | 10.0 | 0 | 0 | 0 | No |
| 126 | NS2 | 10.0 | 0 | 0 | 0 | No |
| 127 | NS2 | 10.0 | 0 | 0 | 0 | No |
| 128 | NS2 | 10.0 | 0 | 2 | 0 | Yes |
| 129 | NS2 | 10.0 | 0 | 0 | 0 | No |
| 130 | NS2 | 10.0 | 0 | 3 | 0 | Yes |
| 131 | NS2 | 10.0 | 0 | 1 | 0 | Yes |
| 132 | NS2 | 10.0 | 0 | 0 | 0 | No |
| 133 | NS2 | 10.0 | 0 | 1 | 0 | Yes |
| 134 | NS2 | 10.0 | 0 | 0 | 0 | No |
| 135 | NS2 | 10.0 | 0 | 1 | 0 | Yes |
| 136 | NS2 | 10.0 | 0 | 0 | 0 | No |
| 137 | NS3 | 0.02 | 0 | 0 | 0 | No |
| 138 | NS3 | 0.02 | 0 | 0 | 0 | No |
| 139 | NS3 | 0.02 | 0 | 0 | 0 | No |
| 140 | NS3 | 0.02 | 0 | 0 | 0 | No |
| 141 | NS3 | 0.02 | 0 | 0 | 0 | No |

| Candidate No. | Composition | Cooling rate ($K\ ps^{-1}$) | 5+ Si count | FO count | 3-coordinate O count | Rejected |
| --- | --- | --- | --- | --- | --- | --- |
| 142 | NS3 | 0.02 | 0 | 0 | 0 | No |
| 143 | NS3 | 0.02 | 0 | 0 | 0 | No |
| 144 | NS3 | 0.02 | 0 | 0 | 0 | No |
| 145 | NS3 | 0.02 | 0 | 0 | 0 | No |
| 146 | NS3 | 0.02 | 0 | 0 | 0 | No |
| 147 | NS3 | 0.02 | 0 | 0 | 0 | No |
| 148 | NS3 | 0.02 | 0 | 0 | 0 | No |
| 149 | NS3 | 0.02 | 0 | 0 | 0 | No |
| 150 | NS3 | 0.02 | 0 | 0 | 0 | No |
| 151 | NS3 | 0.02 | 0 | 0 | 0 | No |
| 152 | NS3 | 0.02 | 0 | 0 | 0 | No |
| 153 | NS3 | 0.02 | 0 | 0 | 0 | No |
| 154 | NS3 | 0.02 | 0 | 0 | 0 | No |
| 155 | NS3 | 0.02 | 0 | 0 | 0 | No |
| 156 | NS3 | 0.02 | 0 | 0 | 0 | No |
| 157 | NS3 | 0.1 | 0 | 0 | 0 | No |
| 158 | NS3 | 0.1 | 0 | 0 | 0 | No |
| 159 | NS3 | 0.1 | 0 | 0 | 0 | No |
| 160 | NS3 | 0.1 | 0 | 0 | 0 | No |
| 161 | NS3 | 0.1 | 0 | 0 | 0 | No |
| 162 | NS3 | 0.1 | 0 | 0 | 0 | No |
| 163 | NS3 | 0.1 | 0 | 0 | 0 | No |
| 164 | NS3 | 0.1 | 1 | 0 | 0 | Yes |
| 165 | NS3 | 0.1 | 0 | 0 | 0 | No |
| 166 | NS3 | 0.1 | 0 | 0 | 0 | No |
| 167 | NS3 | 0.1 | 0 | 0 | 0 | No |
| 168 | NS3 | 0.1 | 0 | 0 | 0 | No |
| 169 | NS3 | 0.1 | 0 | 0 | 0 | No |
| 170 | NS3 | 0.1 | 0 | 0 | 0 | No |
| 171 | NS3 | 0.1 | 0 | 0 | 0 | No |
| 172 | NS3 | 0.1 | 0 | 0 | 0 | No |
| 173 | NS3 | 0.1 | 0 | 0 | 0 | No |
| 174 | NS3 | 0.1 | 0 | 0 | 0 | No |

| Candidate No. | Composition | Cooling rate (K $ps^{-1}$) | 5+ Si count | FO count | 3-coordinate O count | Rejected |
| --- | --- | --- | --- | --- | --- | --- |
| 175 | NS3 | 0.1 | 0 | 0 | 0 | No |
| 176 | NS3 | 0.1 | 0 | 0 | 0 | No |
| 177 | NS3 | 1.0 | 0 | 0 | 0 | No |
| 178 | NS3 | 1.0 | 0 | 0 | 0 | No |
| 179 | NS3 | 1.0 | 0 | 0 | 0 | No |
| 180 | NS3 | 1.0 | 0 | 0 | 0 | No |
| 181 | NS3 | 1.0 | 0 | 0 | 0 | No |
| 182 | NS3 | 1.0 | 0 | 0 | 0 | No |
| 183 | NS3 | 1.0 | 0 | 1 | 0 | Yes |
| 184 | NS3 | 1.0 | 0 | 0 | 0 | No |
| 185 | NS3 | 1.0 | 0 | 0 | 0 | No |
| 186 | NS3 | 1.0 | 0 | 0 | 0 | No |
| 187 | NS3 | 1.0 | 0 | 0 | 0 | No |
| 188 | NS3 | 1.0 | 0 | 0 | 0 | No |
| 189 | NS3 | 1.0 | 0 | 0 | 0 | No |
| 190 | NS3 | 1.0 | 0 | 0 | 0 | No |
| 191 | NS3 | 1.0 | 0 | 0 | 0 | No |
| 192 | NS3 | 1.0 | 0 | 0 | 0 | No |
| 193 | NS3 | 1.0 | 0 | 0 | 0 | No |
| 194 | NS3 | 1.0 | 0 | 0 | 0 | No |
| 195 | NS3 | 1.0 | 0 | 0 | 0 | No |
| 196 | NS3 | 1.0 | 0 | 1 | 0 | Yes |
| 197 | NS3 | 10.0 | 1 | 0 | 0 | Yes |
| 198 | NS3 | 10.0 | 0 | 0 | 0 | No |
| 199 | NS3 | 10.0 | 0 | 0 | 0 | No |
| 200 | NS3 | 10.0 | 0 | 0 | 0 | No |
| 201 | NS3 | 10.0 | 0 | 0 | 0 | No |
| 202 | NS3 | 10.0 | 0 | 1 | 0 | Yes |
| 203 | NS3 | 10.0 | 1 | 0 | 0 | Yes |
| 204 | NS3 | 10.0 | 0 | 0 | 0 | No |
| 205 | NS3 | 10.0 | 0 | 0 | 0 | No |
| 206 | NS3 | 10.0 | 0 | 0 | 0 | No |
| 207 | NS3 | 10.0 | 0 | 1 | 0 | Yes |

| Candidate No. | Composition | Cooling rate ($K\ ps^{-1}$) | 5+ Si count | FO count | 3-coordinate O count | Rejected |
|---|---|---|---|---|---|---|
| 208 | NS3 | 10.0 | 0 | 0 | 0 | No |
| 209 | NS3 | 10.0 | 0 | 0 | 0 | No |
| 210 | NS3 | 10.0 | 0 | 0 | 0 | No |
| 211 | NS3 | 10.0 | 0 | 1 | 0 | Yes |
| 212 | NS3 | 10.0 | 0 | 0 | 0 | No |
| 213 | NS3 | 10.0 | 0 | 0 | 0 | No |
| 214 | NS3 | 10.0 | 0 | 1 | 0 | Yes |
| 215 | NS3 | 10.0 | 0 | 0 | 0 | No |
| 216 | NS3 | 10.0 | 0 | 0 | 0 | No |
| 217 | NS3 | 10.0 | 0 | 0 | 0 | No |
| 218 | NS3 | 10.0 | 0 | 0 | 0 | No |
| 219 | NS3 | 10.0 | 0 | 2 | 0 | Yes |
| 220 | NS3 | 10.0 | 0 | 1 | 0 | Yes |
| 221 | NS3 | 10.0 | 1 | 0 | 0 | Yes |
| 222 | NS3 | 10.0 | 0 | 0 | 0 | No |
| 223 | NS3 | 10.0 | 0 | 0 | 0 | No |
| 224 | NS3 | 10.0 | 0 | 1 | 0 | Yes |
| 225 | NS3 | 10.0 | 1 | 0 | 0 | Yes |
| 226 | NS3 | 10.0 | 0 | 0 | 0 | No |
| 227 | NS3 | 10.0 | 0 | 0 | 0 | No |

In Table S2, “Rejected = Yes” means that at least one defect-free screening criterion was not met, and FO means free oxygen. The three listed defect-count columns summarize observed categories and are not an exhaustive set of all criteria. The complete screening rule is given in Section S1.

# S2. Radial distribution functions for coordination cutoffs

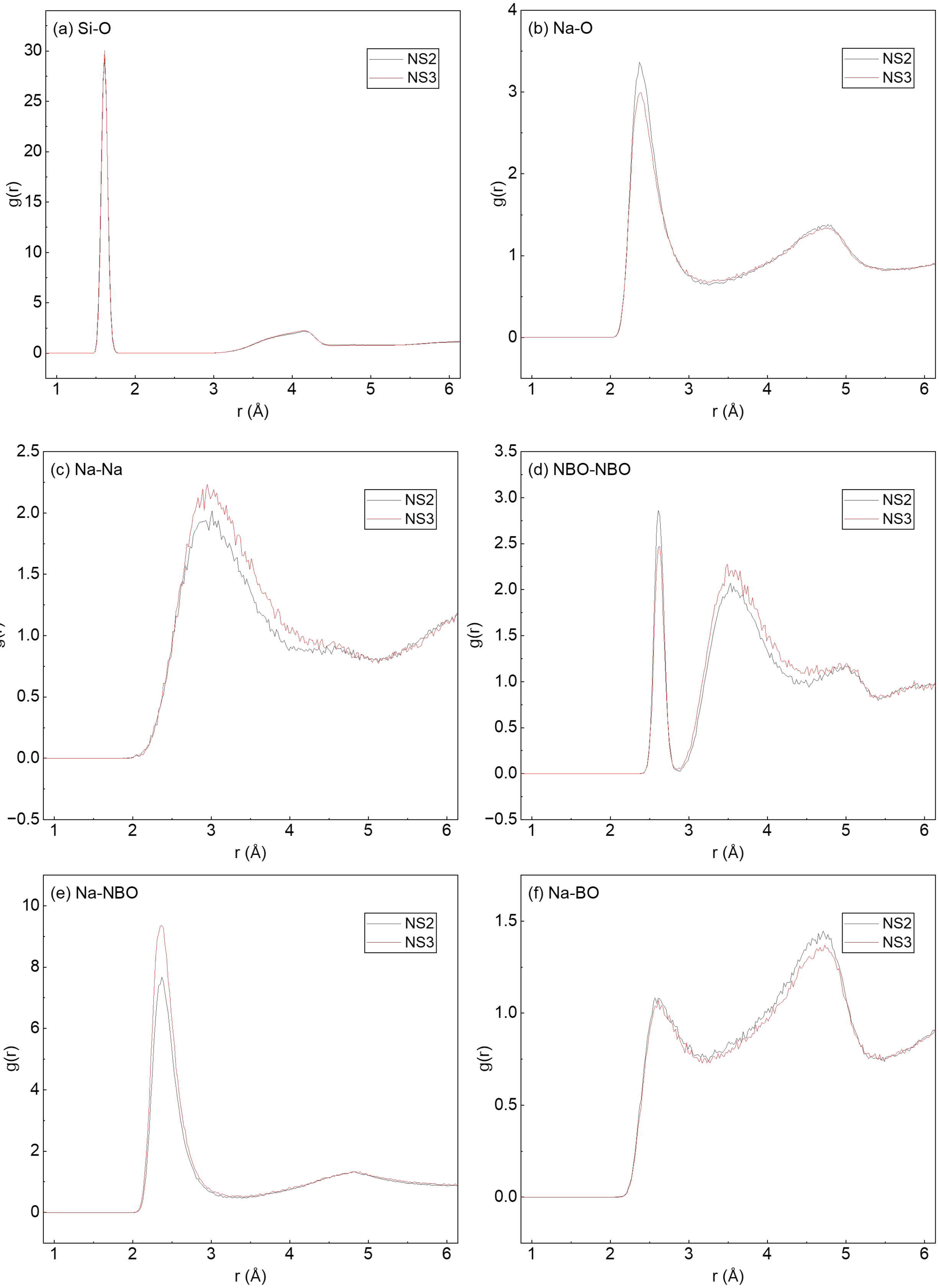

**Figure S1. Partial radial distribution functions, g(r), for NS2 and NS3: (a) Si–O, (b) Na–O, (c) Na–**

**Na, (d) NBO–NBO, (e) Na–NBO, and (f) Na–BO. Gray and red curves represent NS2 and NS3, respectively.**

# S3. Ring-centered Na environments and comparison with soda–lime silicate glass

Ring-centered Na environments and Na-centered oxygen coordination were evaluated for the same 144 selected independent configurations (18 per composition and cooling rate). Figure S2 presents the mean of within-configuration ring-to-nearest-Na distances, assigning equal weight to each configuration rather than pooling all rings as independent observations. Non-winding six-membered Si rings were analyzed using unwrapped ring coordinates and triclinic minimum-image vectors. Figure S3 reports configuration-level Na-centered BO and NBO coordination. For a common Na–O cutoff, Na-centered and oxygen-centered coordination are linked by counting the same contact pairs, but differ in their normalization: $N(Na) \times CN(Na–NBO) = N(NBO) \times CN(NBO–Na)$, and analogously for BO.

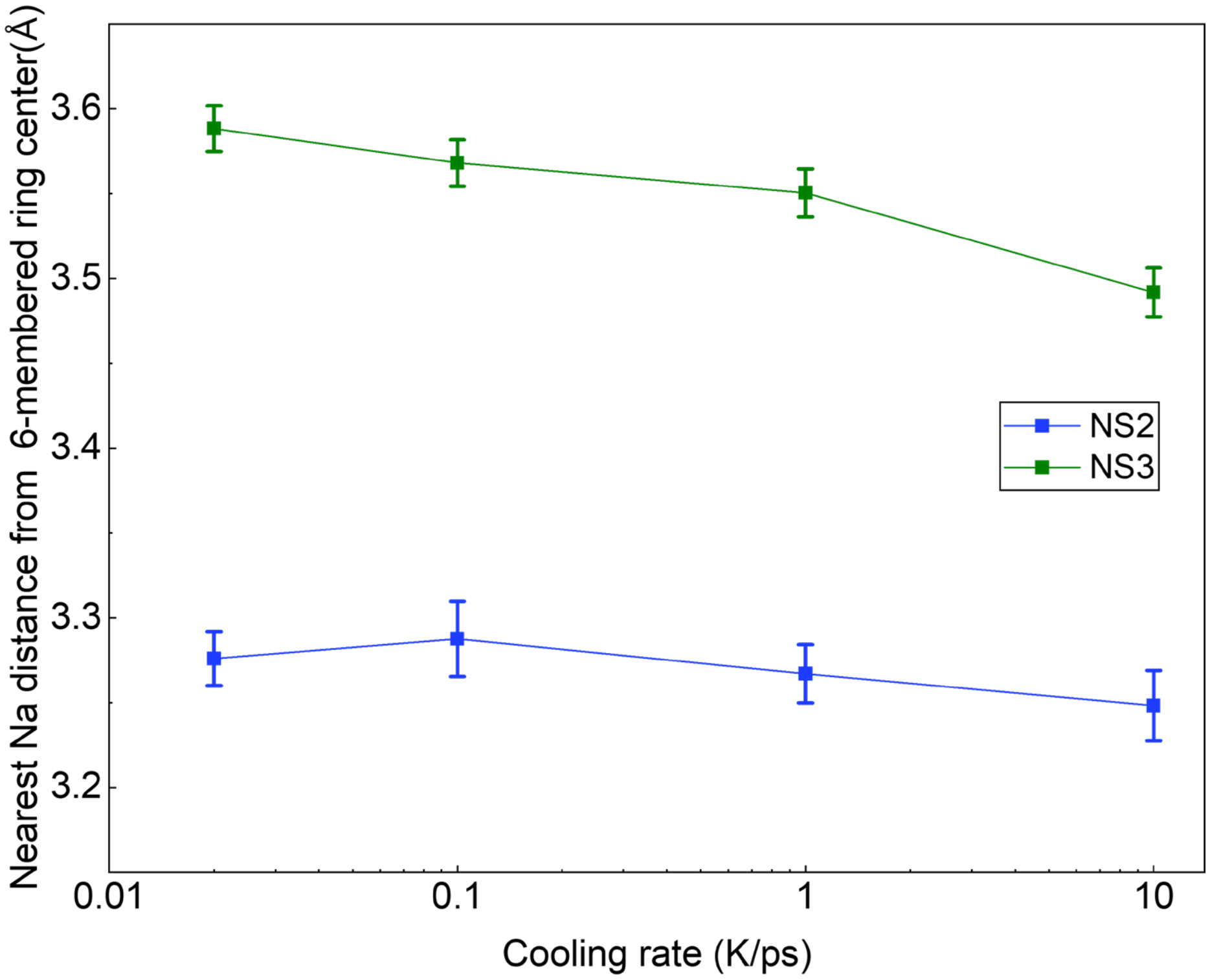

**Figure S2. Nearest-Na distance from six-member-ring centers. Mean nearest-Na distance from the center of non-winding six-membered Si rings in NS2 and NS3 versus cooling rate. Ring coordinates were unwrapped with triclinic minimum-image vectors before ring centers and nearest-Na distances were determined. Distances were first averaged across valid rings within each configuration and then across 18 independent configurations per group; error bars are the configuration-level SEM.**

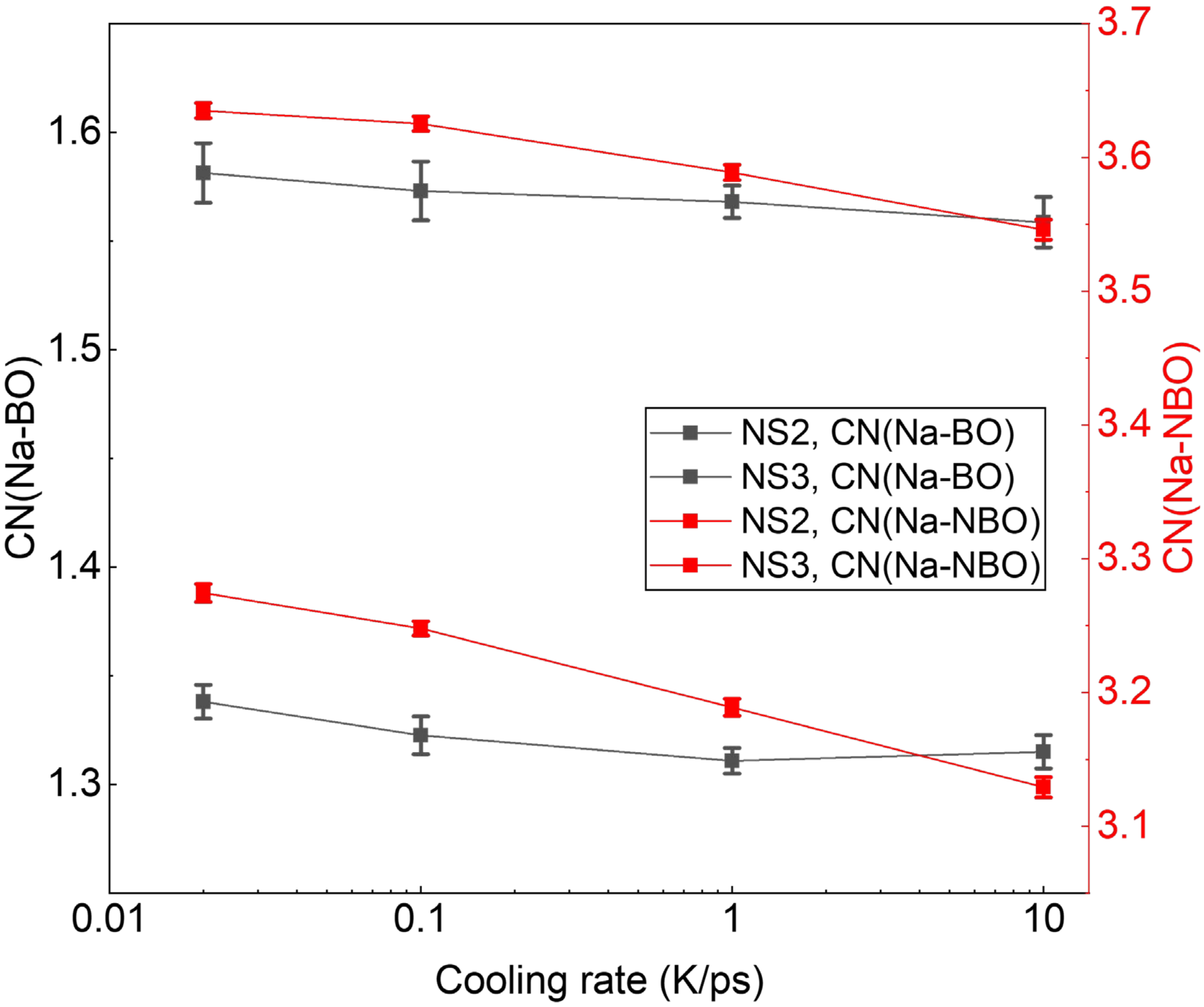

**Figure S3. Cooling-rate dependence of Na-centered coordination. Mean BO and NBO neighbor counts around Na for NS2 and NS3, using a 3.0 Å Na–O cutoff. Values are averaged first within each independent configuration and then across 18 configurations per group; error bars indicate configuration-level SEM. Na-centered CN(Na–BO) and CN(Na–NBO) differ in normalization from the oxygen-centered CN(BO–Na) and CN(NBO–Na) used in the regression models, although each corresponding pair counts the same Na–O contacts.**

## S4. Cooling-rate dependence of $Q_n$ distribution

**Table S4. Cooling-rate dependence of $Q^0$–$Q^4$ fractions in NS2 and NS3 sodium silicate glasses. Values are mean ± standard error of the mean (SEM), in percent, across 18 independent configurations for each composition and cooling rate. SEM = $s/\sqrt{18}$, where s is the sample standard deviation of the 18 configuration-level $Q^n$ fractions. $Q^n$ denotes a $SiO_4$ tetrahedron with n bridging oxygens, classified using a 2.00 Å Si–O cutoff.**

| Composition | Cooling rate (K $ps^{-1}$) | $Q^0$ (%) | $Q^1$ (%) | $Q^2$ (%) | $Q^3$ (%) | $Q^4$ (%) |
| --- | --- | --- | --- | --- | --- | --- |
| NS2 | 0.02 | 0.086 ± 0.026 | 2.815 ± 0.178 | 21.753 ± 0.265 | 47.704 ± 0.515 | 27.642 ± 0.313 |
| NS2 | 0.1 | 0.136 ± 0.029 | 2.944 ± 0.115 | 21.191 ± 0.311 | 48.241 ± 0.404 | 27.488 ± 0.195 |
| NS2 | 1 | 0.080 ± 0.020 | 3.154 ± 0.129 | 21.562 ± 0.203 | 47.093 ± 0.356 | 28.111 ± 0.215 |
| NS2 | 10 | 0.111 ± 0.018 | 2.883 ± 0.163 | 22.019 ± 0.247 | 46.870 ± 0.385 | 28.117 ± 0.244 |
| NS3 | 0.02 | 0.000 ± 0.000 | 1.045 ± 0.060 | 10.558 ± 0.159 | 42.416 ± 0.340 | 45.981 ± 0.183 |
| NS3 | 0.1 | 0.017 ± 0.009 | 0.951 ± 0.066 | 10.531 ± 0.183 | 42.687 ± 0.337 | 45.815 ± 0.178 |
| NS3 | 1 | 0.039 ± 0.018 | 0.829 ± 0.061 | 10.376 ± 0.165 | 43.273 ± 0.283 | 45.484 ± 0.152 |
| NS3 | 10 | 0.022 ± 0.013 | 0.752 ± 0.048 | 10.310 ± 0.209 | 43.704 ± 0.442 | 45.213 ± 0.231 |